\documentclass[unicode,runningheads,envcountsame,envcountsect,a4paper,dvipsnames,12pt]{llncs}
\usepackage{fullpage}
\usepackage{etoolbox}
\patchcmd{\abstract}{\small}{\normalsize}{}{}
\patchcmd{\thebibliography}{\small}{\normalsize}{}{}
\makeatletter
\patchcmd{\@makecaption}{\small}{\normalsize}{}{}
\makeatother
\AtBeginEnvironment{tabular}{\normalsize}
\AtBeginEnvironment{table*}{\normalsize}

\usepackage[T1]{fontenc}

\usepackage{orcidlink}
\renewcommand{\orcidID}[1]{\orcidlink{#1}}

\usepackage{enumitem}

\usepackage{graphicx} 
\usepackage{float}
\usepackage{hyperref}
\usepackage{tikz}
\usepackage{amsmath,amssymb}
\usepackage[capitalize,nameinlink]{cleveref}

\usetikzlibrary{positioning, shapes.geometric, calc, arrows.meta}

\spnewtheorem{myclaim}{Claim}[theorem]{\itshape}{\upshape}
\crefname{myclaim}{Claim}{Claims}

\newenvironment{claimproof}[1][Proof of Claim]{%
  \par\noindent\textit{#1.}~%
}{%
  \hfill$\lrcorner$\par\addvspace{\topsep}%
}

\newcommand{\STC}{\textsc{Spanning Tree Congestion}}
\newcommand{\wt}{\mathrm{w}} 
\newcommand{\stc}{\mathrm{stc}} 
\newcommand{\cng}{\mathrm{cng}} 
\newcommand{\pw}{\mathrm{pw}} 
\newcommand{\sgn}{\mathrm{sgn}} 

\usepackage{xcolor}
\usepackage{mathtools}

\definecolor{darkred}{rgb}{0.8,0,0}

\usepackage[mathlines]{lineno}
\newcommand*\patchAmsMathEnvironmentForLineno[1]{
  \expandafter\let\csname old#1\expandafter\endcsname\csname #1\endcsname
  \expandafter\let\csname oldend#1\expandafter\endcsname\csname end#1\endcsname
  \renewenvironment{#1}
     {\linenomath\csname old#1\endcsname}
     {\csname oldend#1\endcsname\endlinenomath}}
\newcommand*\patchBothAmsMathEnvironmentsForLineno[1]{
  \patchAmsMathEnvironmentForLineno{#1}
  \patchAmsMathEnvironmentForLineno{#1*}}
\AtBeginDocument{
\patchBothAmsMathEnvironmentsForLineno{equation}
\patchBothAmsMathEnvironmentsForLineno{align}
\patchBothAmsMathEnvironmentsForLineno{flalign}
\patchBothAmsMathEnvironmentsForLineno{alignat}
\patchBothAmsMathEnvironmentsForLineno{gather}
\patchBothAmsMathEnvironmentsForLineno{multline}
}

\let\doendproof\endproof
\renewcommand\endproof{~\hfill$\qed$\doendproof}

\begin{document}

\title{Hardness proofs for XNLP and XALP using \\ Generalized Unary Bin Packing\thanks{%
Partially supported
by JSPS KAKENHI Grant Numbers 
JP22H00513, 
JP24H00697, 
JP25K03076, 
JP25K03077, 
by JST, CRONOS, Japan Grant Number JPMJCS24K2. 
}}
%

\author{
Hans L. Bodlaender\inst{1}\orcidID{0000-0002-9297-3330}
\and
Tesshu Hanaka\inst{2}\orcidID{0000-0001-6943-856X}
\and
Yota Otachi\inst{3}\orcidID{0000-0002-0087-853X}
}

\authorrunning{H.L. Bodlaender et al.}

\institute{%
Utrecht University, Utrecht, the Netherlands.
\email{h.l.bodlaender@uu.nl}
\and
Kyushu University, Fukuoka, Japan.
\email{hanaka@inf.kyushu-u.ac.jp}
\and
Institute of Science Tokyo, Tokyo, Japan.
\email{otachi@comp.isct.ac.jp}
}

\maketitle


\begin{abstract}
    In this paper, we consider the problem \textsc{Generalized Unary Bin Packing}, the generalization of \textsc{Unary Bin Packing} where each
    item has an assigned subset of the bins where it can be assigned to. To an instance of this problem, we can assign the hypergraph, with each bin a vertex, and for each item, a hyperedge that gives the bins the item can be assigned to. We show that even when the hypergraph is a graph (i.e., each item can be assigned to exactly two bins), this problem is XNLP-complete when parameterized by the pathwidth of this graph, and XALP-complete when parameterized by the treewidth of this graph.

    Using these XNLP- and XALP-completeness results, we give simple proofs for the complexity of several graph problems when we take the treewidth or pathwidth as parameter: with reductions from
    \textsc{Generalized Unary Bin Packing}, we show that each of the following problems is XALP-complete with treewidth as parameter, and XNLP-complete with pathwidth as parameter: 
\textsc{Equitable Connected Partition},
$r$-\textsc{Grouped Dominating Set} with $r$ as part of the input,
connected Nash stability and egalitarian welfare in additively
separable hedonic games with unary arc values,
\textsc{Unary Weighted Vertex Integrity}, and
\textsc{Spanning Tree Congestion}. 

\end{abstract}


\section{Introduction}
In this paper, we look at the parameterized complexity of various graph problems, with treewidth or pathwidth as parameter. 
Many problems that are in XP for treewidth but not known to be fixed-parameter tractable were shown to be complete for the
recently introduced class XALP \cite{BodlaenderGJPP22a}, see e.g., \cite{BodlaenderGJPP22a,BodlaenderMOPL23}; and, with other almost identical proofs, complete for the class XNLP when we use the pathwidth of the graph as parameter~\cite{BodlaenderGNS24}. Such results not only pinpoint the exact complexity
of the problem, but also give an indication that an XP algorithm has to use `much' memory, due to a conjecture of Pilipczuk and Wrochna~\cite{PilipczukW18}.

In this paper, we look at a generalization of \textsc{Unary Bin Packing} and show that it can be the starting point for XNLP-hardness proofs with pathwidth as parameter,
and XALP-hardness proofs with treewidth as parameter, for a diverse set of graph
problems. Interestingly, in several cases, we can use an existing W[1]-hardness proof,
and using the \textsc{Generalized Unary Bin Packing} perspective, the same or almost the same
proof gives XNLP-hardness for pathwidth and XALP-hardness for treewidth.

\textsc{Unary Bin Packing} is the problem where we are given a collection of items, each with a size given in unary, and a number of bins, each with capacity $B$ (also given in unary) and we ask if we can place each item in one of the bins, such that for each bin, the total size of items in the bin does not exceed $B$. 
As a decision problem, \textsc{Unary Bin Packing} is NP-complete (or, equivalently stated, \textsc{Bin Packing} is strongly NP-complete)~\cite{GareyJ79}. Here, we are interested in the parameterized version of the problem. A seminal result is the W[1]-hardness proof of \textsc{Unary Bin Packing} with the number of bins as parameter, by Jansen et al.~\cite{jansen2013bin}.
It is unknown for which parameterized class \textsc{Unary Bin Packing} is complete --- it is not hard to transform a textbook dynamic programming algorithm for this problem into a membership proof for XNLP, but the problem seems to lack the structure needed to obtain an XNLP-hardness proof.

In this paper, we look at the variant, where for each item $i$, we specify a subset $S_i$ of the bins, and we look at a solution with the additional requirement that an item is only placed in one of the bins of its associated subset. See Section~\ref{section:preliminaries} for the precise definition. We call this variant the \textsc{Generalized Unary Bin Packing} problem, or GUBP for short. To each instance of
GUBP we can associate a hypergraph, the \emph{Item-Bin hypergraph} --- for each bin, we take a vertex, and for each item, we take a hyperedge that contains the vertices that represent the bins into which the item can be placed.
A special case is when each item has precisely two bins into which it can be placed (i.e., each $|S_i|=2$) --- in that case, the Item-Bin hypergraph is a graph, which we call the \emph{Item-Bin graph}. (Note that this graph can have parallel edges.)

Hanaka et al.~\cite{HanakaLVY24} have observed that it follows from the W[1]-hardness proof of Jansen et al.~\cite{jansen2013bin} that \textsc{Generalized Unary Bin Packing} with the number of bins as parameter, is W[1]-hard, in the case that each item has two bins in which it can be placed, i.e., when the instance has an associated Item-Bin graph.
(Curiously, the parameter is thus the number of vertices of the graph --- the complexity of the problem comes from the fact that there can be parallel edges of different weights/sizes.)

We will show that \textsc{Generalized Unary Bin Packing} is complete for
the class XNLP when each $S_i$ has size two with the pathwidth of the
associated graph as parameter, and complete for the class XALP when each $S_i$ has size~$2$ with the treewidth of the
associated graph as parameter; these proofs are an easy transformation from
a problem called \textsc{Target Outdegree Orientation}, which is complete
for XNLP, respectively XALP, with pathwidth, respectively treewidth as parameter. \cref{tab:GUBP} summarizes these results.

\begin{table}[htb]
    \centering
    \begin{tabular}{|c|c|c|}
    \hline 
    Parameter & Complexity & Source \\ \hline
     nb.~of bins   &  W[1]-hard, in XNLP & \cite{jansen2013bin,HanakaLVY24}, $\ast$\\
      pathwidth   &  XNLP-complete & See Section~\ref{section:gubp}~\\
        treewidth   &  XALP-complete & See Section~\ref{section:gubp}~\\
        \hline
    \end{tabular}
    \medskip
    \caption{Parameterized Complexity of \textsc{Generalized Unary Bin Packing}, for instances with an Item-Bin graph. 
    $\ast$:  Membership in XNLP when parameterized by the number of bins can be easily derived from the standard dynamic programming algorithm.
    }
    \label{tab:GUBP}
\end{table}

Using these completeness results, we give for several problems, known to be
W[1]-hard, proofs for XNLP-completeness and XALP-completeness, again 
with pathwidth and treewidth as parameter. Interestingly, these proofs are
also simple adaptations from the existing W[1]-hardness proof --- which, in
each case, was a reduction from \textsc{Unary Bin Packing}.
These results are given in Section~\ref{section:varioushardnessproofs}.

In this way, we establish that \textsc{Generalized Unary Bin Packing} is a very useful and natural
tool to prove hardness for the classes XNLP and XALP for a large variety of parameterized graph problems.


\section{Preliminaries}
\label{section:preliminaries}

\subsection{XNLP and XALP}
The class XNLP is the class of parameterized problems that can be solved on a non-deterministic Turing machine
in $f(k)n^{O(1)}$ time with $f(k)\log n$ memory, with $f$ a computable function.
The class XALP is the class of parameterized problems that can be solved on a non-deterministic Turing machine 
in $f(k)n^{O(1)}$ time with $f(k)\log n$ memory and access to an additional stack with unbounded memory, with $f$ a computable function.
XNLP (under a different name) was introduced by Elberfeld et al.~\cite{ElberfeldST15}; in~\cite{BodlaenderGNS24}, it was shown for various problems that these were complete for this class --- and several followup papers showed many more XNLP-complete problems. XALP was introduced later, as the `tree-variant' of XNLP~\cite{BodlaenderGJPP22a}.

Completeness for the classes XNLP and XALP is defined with help of parameterized log-space reductions.

A \emph{parameterized log-space reduction} from parameterized problem $Q$ to parameterized problem $R$ is
an algorithm $A$ that maps inputs for $Q$ to inputs for $R$, such that
\begin{enumerate}
\item $(x,k)\in Q \iff A(x,k)\in R$.
\item $A$ uses time $f(k)n^c$ for a computable function $f$ and constant
$c$.
\item If $A(x,k)=(x',k')$, then $k'\leq g(k)$ for a computable function $g$.
\item The space used by $A$ is bounded by $O(h(k) + \log n)$ for a computable function~$h$.
\end{enumerate}

\subsection{Graph theoretic notions}
We say a graph is \emph{simple} if it has no loops or parallel edges. We say that a directed graph $G'=(V,A)$ is
an \emph{orientation} of an undirected graph $G=(V,E)$, if $G'$ can be obtained from
$G$ by giving each edge in $E$ a direction, i.e., each edge $\{v,w\}$ is replaced by either the arc $(v,w)$ or the arc $(w,v)$.

A \emph{tree decomposition} of a graph $G=(V,E)$ is a pair $(\{X_i~|~i\in I\},T=(I,F))$ with $T$ a tree, and each $X_i$ a subset of $V$, such that
\begin{enumerate}
    \item $\bigcup_{i\in I} X_i = V$.
    \item For each $\{v, w\} \in E$, there is an $i\in I$ with $v \in X_i$ and $w\in X_i$.
    \item For each $v\in V$, the nodes $I_v = \{i\in I ~|~ v\in X_i\}$ form a connected subtree of $T$.
\end{enumerate}
The \emph{width} of a tree decomposition $(\{X_i~|~i\in I\},T=(I,F))$ is $\max_{i\in I} |X_i|-1$, and the \emph{treewidth} of $G$ is the minimum width of a tree decomposition of $G$.

A \emph{path decomposition} is a tree decomposition $(\{X_i~|~i\in I\},P=(I,F))$ with $P$ a path. The \emph{pathwidth} $\pw(G)$ of a graph $G$ is the minimum width of a path decomposition of $G$.

\paragraph*{Supplied decompositions and membership.}
For parameterizations by pathwidth or treewidth, we follow the convention of Bodlaender et al.~\cite{BodlaenderGNS24,BodlaenderGJPP22a}
and assume that a corresponding decomposition is supplied as part of the input, with its width as the parameter.
Membership in XNLP or XALP can often be established by adapting a standard XP dynamic program over a nice form of this decomposition.
Suppose that the dynamic program records feasible partial solutions, each state can be stored in $f(w) \log N$ bits,
and its local transition and acceptance conditions can be checked in $f(w) N^{O(1)}$ time and $f(w) \log N$ space, 
where $w$ is the decomposition width, $N$ is the input length, and $f$ is a computable function.
We nondeterministically guess compatible states instead of constructing the full tables.
On a path decomposition, only two consecutive states have to be kept, giving membership in XNLP\@.
On a tree decomposition, the auxiliary stack stores a pending child state while the other subtree is checked, giving membership in XALP.
In both cases, only polynomially many transitions are verified, so the total running time is $f(w) N^{O(1)}$.

In the membership arguments below, we describe only the information stored in a state; all counters are polynomially bounded in the input length, and the standard local updates are left implicit.

\subsection{Generalized Unary Bin Packing}
We now introduce the \textsc{Generalized Unary Bin Packing} problem formally. Below, we give the problem in its version without a parameter, where we demand that each bin is entirely filled.

\begin{verse}
    \textsc{Generalized Unary Bin Packing} \\
    \textbf{Given:} Positive integers $a_1, a_2, \ldots, a_n, B$ given in unary, a positive integer $k\leq n$, and a set $S_i\subseteq [1,k]$ for every $i \in [n]$.
 \\
    \textbf{Question:} Is there an assignment
    $f \colon \{1,\ldots, n\} \to \{1, \ldots, k\}$ of items to bins such that 
    \begin{itemize}
      \item $f(i) \in S_i$ for all $i \in [n]$, and
      \item $\sum_{f(i)=j} a_i = B$ for all $j \in [k]$?
    \end{itemize}
\end{verse}

We can also consider two variants of this. In the first, we require that the total weight of items in a bin is at most $B$, i.e., the condition for the assignment becomes:
\[\forall j\in [1,k]: \sum_{f(i)=j} a_i \leq B\]
In the second variant, we require that for each bin, the total weight of items in it is at least $B$, i.e., we have the condition: 
\[\forall j\in [1,k]: \sum_{f(i)=j} a_i \geq  B\]
Some hardness proofs are easier when we demand equality, others when we demand that each bin has weight at most $B$, and others when we demand that each bin has weight at least $B$.
On instances satisfying $\sum_{i \in [n]} a_{i} = kB$, these variants have the same set of valid solutions.
Indeed, if every bin receives at most $B$, or every bin receives at least $B$, the total size forces every bin to receive exactly $B$.

Recall from the introduction that we associated with each instance the Item-Bin hypergraph or Item-Bin graph. 
Given an instance as described above, the associated Item-Bin hypergraph is the hypergraph, with as vertex set 
the set $[1,k]$ of integers from $1$ to $k$, and for each $i\in [1,n]$, the set $S_i$ is one hyperedge in this hypergraph.
If we have for each $i\in [1,n]$ that $|S_i|=2$, then the Item-Bin hypergraph is a graph, possibly with parallel edges --- we call this the Item-Bin graph. In Section~\ref{section:gubp}, we will see that for the parameterizations by treewidth and pathwidth, we can assume that the graph is simple, i.e., has no parallel edges and still have the same completeness results.

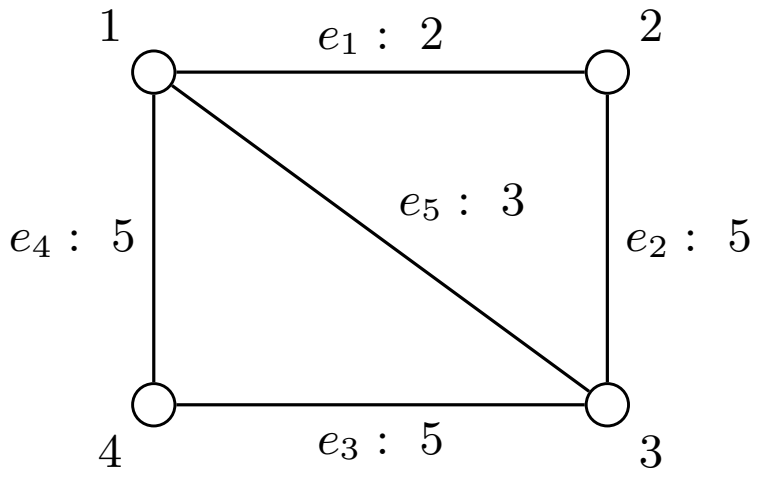
\begin{figure}[H]
    \centering
    \begin{minipage}[c]{0.43\textwidth}
        \centering
        \setlength{\tabcolsep}{3pt}
        $k=4,\quad B=5$\par\medskip
        \begin{tabular}{ccl}
            Item $i$ & Weight $a_i$ & Allowed bins $S_i$ \\
            \hline
            $1$ & $2$ & $\{1,2\}$ \\
            $2$ & $5$ & $\{2,3\}$ \\
            $3$ & $5$ & $\{3,4\}$ \\
            $4$ & $5$ & $\{1,4\}$ \\
            $5$ & $3$ & $\{1,3\}$
        \end{tabular}
    \end{minipage}\hfill
    \begin{minipage}[c]{0.53\textwidth}
        \centering

\begin{tikzpicture}[
    bin/.style={circle, draw=black, fill=white, line width=0.55pt,
        minimum size=2.8mm, inner sep=0pt},
    item/.style={line width=0.6pt},
    every node/.style={font=\small},
    every label/.style={font=\small, inner sep=2pt},
    label distance=1pt
]
    \node[bin, label=above left:{$1$}] (b1) at (0,2.2) {};
    \node[bin, label=above right:{$2$}] (b2) at (3,2.2) {};
    \node[bin, label=below right:{$3$}] (b3) at (3,0) {};
    \node[bin, label=below left:{$4$}] (b4) at (0,0) {};

    \draw[item] (b1) -- node[above] {$e_{1}:\ 2$} (b2);
    \draw[item] (b2) -- node[right] {$e_{2}:\ 5$} (b3);
    \draw[item] (b3) -- node[below] {$e_{3}:\ 5$} (b4);
    \draw[item] (b4) -- node[left] {$e_{4}:\ 5$} (b1);
    \draw[item] (b1) -- node[above right] {$e_{5}:\ 3$} (b3);
\end{tikzpicture}
    \end{minipage}
    \caption{A \textsc{Generalized Unary Bin Packing} instance (left)
    and its Item-Bin graph (right).
    Vertices represent bins, and edge $e_i$ has endpoints $S_i$;
    each edge label specifies the item and its weight.}
    \label{fig:gubp-example}
\end{figure}

For example, consider the instance with $n=5$, $k=4$, and $B=5$
in \cref{fig:gubp-example}.
The assignment $(f(1),\ldots,f(5))=(1,2,3,4,1)$ is a solution:
bin~$1$ receives items~$1$ and~$5$ of total weight $2+3=5$,
and each other bin receives one item of weight~$5$.

\noindent\begin{minipage}{\textwidth}
\begin{theorem}[\cite{jansen2013bin,HanakaLVY24}]
    \begin{enumerate}[topsep=2pt, partopsep=0pt, itemsep=2pt]
        \item \textsc{Generalized Unary Bin Packing} is W[1]-hard, parameterized by the number of bins, even when we assume that all hyperedges of the Item-Bin hypergraph contain all vertices.
        \item \textsc{Generalized Unary Bin Packing} is W[1]-hard, parameterized by the number of bins, even when each 
        $|S_i|=2$.
    \end{enumerate}
\end{theorem}
\end{minipage}
\begin{proof}
    1. When in the \textsc{Generalized Unary Bin Packing} we assume that all hyperedges of the Item-Bin hypergraph contain all vertices, then we have the exact-fill variant of \textsc{Unary Bin Packing}, which is W[1]-hard by Jansen et al.~\cite{jansen2013bin}.
    2. Hanaka et al.~\cite{HanakaLVY24} observed that this follows from the proof in \cite{jansen2013bin}.
\end{proof}


\section{Hardness of Generalized Unary Bin Packing}
\label{section:gubp}

In this section, we give a simple proof of the result from which we start all reductions: the XNLP-hardness of \textsc{Generalized Unary Bin Packing} with as
parameter the pathwidth of the Item-Bin graph, and the XALP-hardness of this problem with as parameter the treewidth of the Item-Bin graph, when each item can be placed in exactly two bins. We prove this with a transformation from a problem called \textsc{Target Outdegree Orientation}, defined below.

\begin{minipage}{\textwidth}
\begin{verse}
    \textsc{Target Outdegree Orientation} \\
    \textbf{Given:} Undirected simple graph $G=(V,E)$, edge weight $w(e)\in \mathbf{N}^+$, given in unary, for each vertex a non-negative integer $t_v$, given in unary. \\
    \textbf{Question:} Is there an orientation of $G$, such that for each vertex $v$, the sum of the weights of the outgoing edges is exactly $t_v$?
\end{verse}
\end{minipage}

\begin{theorem}
[\cite{BodlaenderCW22,BodlaenderCW2022-arx}] \textsc{Target Outdegree Orientation} with pathwidth as parameter is XNLP-complete.
\label{theorem:too_pw}
\end{theorem}
\begin{theorem}
[\cite{BodlaenderGJPP22a}] 
\textsc{Target Outdegree Orientation} with treewidth as parameter is XALP-complete.
\label{theorem:too_tw}
\end{theorem}
The treewidth result follows from the XALP-completeness of \textsc{Circulating Orientation}~\cite[Corollary~13]{BodlaenderGJPP22a}, which, after rejecting instances with a vertex of odd weighted degree, is the special case of \textsc{Target Outdegree Orientation} where each $t_{v}$ is half of the total weight of the edges incident to~$v$; membership follows from the general argument in \cref{section:preliminaries}.

The following result, while the proof is simple, is still the cornerstone of this paper --- as said, this result is the starting point for a variety of hardness proofs.

\begin{theorem}
    \textsc{Generalized Unary Bin Packing} with instances where the Item-Bin hypergraph is a graph without parallel edges, parameterized by the pathwidth of the Item-Bin graph is XNLP-complete, and
    parameterized by the treewidth of the Item-Bin graph is XALP-complete.
\end{theorem}
\begin{proof}
For membership, use a nice decomposition with one introduce-edge node for each item of the Item-Bin graph.
A state records, for each bin in the bag, the total size of items already assigned to it.
Each bin must have load $B$ when it is forgotten.
These states satisfy the general membership argument.

Take an input of 
 \textsc{Target Outdegree Orientation}, i.e., a simple undirected graph $G=(V,E)$,
 with edge weights given in unary: $w\colon E \to \mathbb{N}^+$, and for each
 vertex $v\in V$, a non-negative target outdegree $t_v$.
We may assume that $\sum_{v \in V} t_{v} = \sum_{e \in E} w(e)$, since otherwise the orientation instance is a no-instance.

We build an instance of \textsc{Generalized Unary Bin Packing}
as follows. For each vertex $v\in V$, we take one bin, and
we add three additional bins $x_1$, $x_2$, and $x_3$.
For each edge $\{y,z\}$ in $E$, we take an item of weight equal
to $w(\{y,z\})$, and this item can be placed in either bin $y$ or
in bin $z$. 
Set $B = 1+ \max_{v\in V} t_v$.
For each vertex $v\in V$, we take one item of weight $B-t_v$, which can be placed in either bin $v$ or in bin $x_1$.
Finally, we take three items of weight $B$, one which can be placed in bins $x_1$ and $x_2$, one which can be placed in bins $x_2$ and $x_3$, and one which can be placed in bins $x_1$ and $x_3$. This completes the construction of the instance.
The total size of the constructed items is $\sum_{e \in E} w(e) + \sum_{v \in V} (B - t_{v}) + 3B = (|V| + 3)B$.
Thus, the hardness result also holds when the total item size equals the total bin capacity.

Notice that the Item-Bin graph can be constructed as follows.  Take $G=(V,E)$ and add three new vertices $x_1, x_2, x_3$.
Then add the following edges to $G$ to form $G'$:
edges $\{x_1,x_2\}$, $\{x_2,x_3\}$, $\{x_3,x_1\}$, each with weight $B$.
Then, for each original vertex $v\in V$, we add an edge $\{v,x_1\}$ with weight
$B-t_v$. Let $G'$ be the resulting Item-Bin graph.
Since $G$ is simple, $G'$ is simple as well.

\begin{claim}
$G$ has an orientation where each vertex has total weighted outdegree equal to its target, if and only if we can assign each item to a bin to which it can be assigned, such that for each bin the total weight of items equals $B$.
\end{claim}

\begin{claimproof}
Suppose we have an orientation where each vertex $v$ has total weighted outdegree equal to $t_v$. 
Assign items as follows. If an edge $\{y,z\}\in E$ is directed from $y$ to $z$, assign the corresponding item to $y$, otherwise assign it to $z$. Each item which can be assigned to $x_1$ or $v\in V$ is assigned to $v$. The item of weight $B$ that can be assigned to $x_1$ or $x_2$ is assigned to $x_1$; the one of weight $B$ that can be assigned to $x_2$ or $x_3$ is assigned to $x_2$, and the item of weight $B$ that can be assigned to $x_1$ or $x_3$ is assigned to $x_3$. It is easy to verify that now each bin has items of total weight exactly $B$; this is trivial for $x_1$, $x_2$ and $x_3$; for a bin that represents $v\in V$, we have
$t_v$ weight for items representing edges in $G$ that are outgoing in the orientation, and one item of weight $B-t_v$.

Now, suppose we have an assignment of items to bins such that each bin has items of total weight exactly $B$. First, the three items that can go to $x_1$, $x_2$ and $x_3$ of weight $B$ fill these three bins entirely. Thus, all items that could go to $x_1$ and a bin for $v\in V$, must go to $v$. That leaves $B - (B-t_v) = t_v$ for items that are associated with edges of $v$. For each
edge $\{x,y\}\in E$, if we assign the associated item to $x$, then direct that edge from $x$ to $y$, otherwise (when it is assigned to $y$), direct it from $y$ to $x$. This gives an orientation of $G$ with each vertex $v$ a total weight of outgoing edges $t_v$.    
\end{claimproof}

Finally, notice that the treewidth of $G'$ is at most $3$ larger than the treewidth of $G$, and the pathwidth of $G'$ is at most $3$ larger than the pathwidth of $G$ --- take a tree decomposition or path decomposition of $G$ and add $x_1$, $x_2$, and $x_3$ to all bags.
Also, it is not hard to see that the instance of \textsc{Generalized Unary Bin Packing} can be constructed in logarithmic space.
The result now follows from \cref{theorem:too_pw,theorem:too_tw}.
\end{proof}


\section{Hardness Proofs through Generalized Unary Bin Packing}
\label{section:varioushardnessproofs}
In this section, we show for various problems XNLP-hardness with pathwidth as parameter, or XALP-hardness with treewidth as parameter. In each case, we apply the same method --- we take an instance of \textsc{Generalized Unary Bin Packing}, and replace each bin with a bin-gadget, and each item with an item gadget --- with the item gadget connected to the bins in which it can be placed. In several cases, we could just take an existing W[1]-hardness proof that was a reduction from (standard) \textsc{Bin Packing} (i.e., using the W[1]-hardness result from \cite{jansen2013bin}), and make minor modifications to lift the
result to get XNLP-hardness or XALP-hardness.

Each of the proofs has the following shape: for each bin, we make a 
gadget, and for each item we have a gadget --- with the only edges outside gadgets are edges between a bin gadget and an item gadget when that item can be placed in that bin. 
One of the elements of a parameterized proof is that the
parameter of the constructed instance is bounded, which here means that the constructed graph must have a treewidth or pathwidth that is bounded by a function of the treewidth or
pathwidth of the Item-Bin graph. 

Such proofs for bounding the width in this section use the same simple observation.
For each item $i$, choose a bag $X$ containing its two allowed bins $j, j' \in S_{i}$ and process its gadget in copies of $X$.
For a path decomposition, insert these copies consecutively beside $X$; 
for a tree decomposition, attach them at $X$ as a path.
We keep the original bag $X$ throughout and only add the vertices needed for the current part of the gadget.
Bin gadgets are handled similarly at a bag containing their bin, and any common auxiliary vertices are kept in every bag.
Thus, it suffices in each construction to count the additional vertices present at the same time.


\subsection{Equitable Connected Partition}
In the \textsc{Equitable Connected Partition} problem, we want to partition a given graph into $p$ connected subgraphs, each with the same number of vertices, or with a number of vertices that differs by at most one. (Note that if $p$ divides $|V|$, then each connected subgraph has $|V|/p$ vertices.)

\begin{verse}
    \textsc{Equitable Connected Partition} \\
    \textbf{Given:} An undirected graph $G=(V,E)$ and a positive integer $p$. \\
    \textbf{Question:} Can we partition $V$ into $p$ sets, $V_1, \ldots, V_p$, such that each $G[V_i]$ is connected, and for
    $i,j\in [p]$: $\left| |V_i|-|V_j| \right| \leq 1$?
\end{verse}

\begin{theorem}
    \textsc{Equitable Connected Partition} is XALP-complete with the treewidth as parameter, and XNLP-complete with the pathwidth as parameter.
\end{theorem}

\begin{proof}
For membership, put $q = \lfloor |V(G)|/p \rfloor$ and view the parts as the components of a guessed spanning subgraph.
A state records the partition of the bag into its current components, their sizes, and the number of completed components.
Completed components must have size $q$ or $q + 1$, and their final number must be $p$.
The general membership argument applies.

    The construction we can use here is almost identical to that in \cite{BlazejKPS24}. (For an earlier
    but more complicated construction, see \cite{GimaO24}.) Take an instance of
\textsc{Generalized Unary Bin Packing}, with integers $a_1, \ldots, a_n$, sets $S_1, \ldots, S_n$, and $k$
bins, and integer $B$. We assume that $\sum_{i} a_{i} = kB$ and $|S_{i}| = 2$. We also assume that each $a_i \le B$.
    
    For each bin, we have one bin vertex; say we have vertices $b_1, \ldots, b_k$, and for each item with weight $a_i$, we have a star with
    $a_i -1$ leaves. Now, connect each root of the star that represents $a_i$ to each vertex $b_j$ with 
    $j \in S_i$ --- i.e., we can place $a_i$ in the $j$th bin. (The only difference with the
    construction by Blazej et al.~\cite{BlazejKPS24} is that we do not connect each root of a star to all bin vertices, but only to those where the item can be placed.) 

Now, set $p$ equal to the number of bins $k$.
Since the constructed graph has $k(B + 1)$ vertices, each part has size $B + 1$.
A connected part without a bin vertex lies in one item star and has at most $B$ vertices, 
so every part contains exactly one bin vertex.
Moreover, every leaf must lie in the same part as its center.
Thus, each item star is placed wholly with one allowed bin, 
and the parts have the required sizes exactly when every bin receives total item size $B$.

Using copies of a bag containing the two allowed bins, process each item star while keeping its center and at most one leaf.
Thus, the width increases by at most two. 
The graph and the supplied decomposition can be constructed in logarithmic space.
\end{proof}

An $r$-\textsc{Grouped Dominating Set} with $k$ units of a graph $G=(V,E)$ is a dominating set $S$ that can be partitioned into $k$ sets
$S_1, \ldots, S_k$ such that each $S_i$ is connected and has size $r$.
In the exact version of the $r$-\textsc{Grouped Dominating Set} problem of Hanaka et al.~\cite{HanakaOOU24}, we are given a graph $G$ and positive integers $r$ and $k$, and ask if $G$ has an $r$-\textsc{Grouped Dominating Set} with exactly $k$ units.

\begin{corollary}
    $r$-\textsc{Grouped Dominating Set} is XALP-complete with treewidth as parameter, 
    and XNLP-complete with pathwidth as parameter.
\end{corollary}

\begin{proof}
Apply the reduction of Hanaka et al.~\cite[Theorem~5.4]{HanakaOOU24} to the instances constructed above, setting $r = |V(G)|/p = B + 1$ and $k = p$.
It adds one pendant vertex to every original vertex. This increases either width by at most~$1$, so the hardness follows.

For membership, a state records the selected bag vertices, which unselected bag vertices are already dominated, 
and the components of a guessed subgraph on the selected vertices.
It also records the size of each component and the number of completed units.
Completed units must have size $r$, and their final number must be $k$.
The general membership argument applies.
\end{proof}


\subsection{Additively Separable Hedonic Game}
An \emph{additively separable hedonic game} is represented by a directed graph $G$ in which each arc $(u,v)$ has an integer value $w(u,v)$, and a missing arc has value zero.
Given a partition $\mathcal{P}$, let $\mathcal{P}(v)$ be the vertex set of
$\mathcal{P}$ containing $v$. The utility $\mathtt{util}_{\mathcal{P}}(u)$ of a vertex $u$ is defined as the sum of weights of outgoing arcs to vertices in the same vertex set in $\mathcal{P}$, i.e., $\mathtt{util}_{\mathcal{P}}(u)=\sum_{v\in\mathcal{P}(u)\setminus\{u\}}w(u,v)$.
A partition is \emph{Nash-stable} if no vertex can strictly improve its utility by moving to another vertex set or by becoming a singleton. It is \emph{connected} if every vertex subset in the partition induces a connected subgraph of the underlying undirected graph.

Determining whether $G$ has a connected Nash-stable partition is known to be W[1]-hard when parameterized by pathwidth, even if all arc values are in $\{-1,1\}$~\cite[Theorem 12]{HanakaL22}.
We strengthen this by a reduction from \textsc{Generalized Unary Bin Packing}.

\begin{theorem}\label{thm:hedonic:Nash}
Determining whether there exists a connected Nash-stable partition in additively separable hedonic games with unary arc values is XNLP/XALP-complete when parameterized by pathwidth/treewidth, respectively, even if all arc values are in $\{-1, 1\}$.
\end{theorem}

\begin{proof}
For membership, we adapt the dynamic program of Hanaka and Lampis~\cite[Theorem~11]{HanakaL22}.
A state records the final coalition partition of the bag, the connectivity already established within each coalition,
and, for each bag vertex, its partial utility in every coalition meeting the bag and its maximum utility in a completed coalition.
Connectedness ensures that a completed coalition cannot acquire further vertices.
With unary arc values, these states satisfy the general membership argument.

\begin{figure}[h]
    \centering

\begin{tikzpicture}[
    x=1cm, y=1cm,
    >={Stealth[length=1.7mm, width=1.1mm]},
    every node/.style={font=\normalfont\normalsize},
    every label/.style={font=\normalfont\normalsize, inner sep=2pt},
    label distance=1.5pt,
    hedonic vertex/.style={
        circle, draw=black, fill=white, line width=0.55pt,
        minimum size=2.8mm, inner sep=0pt
    },
    hedonic arc/.style={->, line width=0.55pt},
    hedonic weight/.style={fill=white, inner sep=1.5pt}
]
    \node[hedonic vertex, label=above:{$v_{i}$}]
        (item) at (0,0) {};
    \node[hedonic vertex, label=left:{$b_{j}$}]
        (left-bin) at (-2.25,-1.9) {};
    \node[hedonic vertex, label=right:{$b_{j'}$}]
        (right-bin) at (2.25,-1.9) {};
    \node[hedonic vertex, label=below:{$b'_{j}$}]
        (left-helper) at (-2.25,-3.65) {};
    \node[hedonic vertex, label=below:{$b'_{j'}$}]
        (right-helper) at (2.25,-3.65) {};

    \draw[hedonic arc] (item) to[bend right=18]
        node[hedonic weight, midway, above left] {$+1$} (left-bin);
    \draw[hedonic arc] (left-bin) to[bend right=18]
        node[hedonic weight, midway, below right] {$-a_{i}$} (item);
    \draw[hedonic arc] (item) to[bend left=18]
        node[hedonic weight, midway, above right] {$+1$} (right-bin);
    \draw[hedonic arc] (right-bin) to[bend left=18]
        node[hedonic weight, midway, below left] {$-a_{i}$} (item);

    \draw[hedonic arc] (left-bin) to[bend right=24]
        node[hedonic weight, midway, left] {$B$} (left-helper);
    \draw[hedonic arc] (left-helper) to[bend right=24]
        node[hedonic weight, midway, right] {$+1$} (left-bin);
    \draw[hedonic arc] (right-bin) to[bend left=24]
        node[hedonic weight, midway, right] {$B$} (right-helper);
    \draw[hedonic arc] (right-helper) to[bend left=24]
        node[hedonic weight, midway, left] {$+1$} (right-bin);
\end{tikzpicture}
    \caption{The local construction for an item $i$ with $S_{i} = \{j, j'\}$.
    The item vertex $v_{i}$ is adjacent to the two bin vertices $b_{j}$ and $b_{j'}$, which have helpers $b'_{j}$ and $b'_{j'}$, respectively.
    Arc labels give their values.
    For the egalitarian construction, replace each displayed value $B$ by $B + 1$.}
    \label{fig:hedonic}
\end{figure}
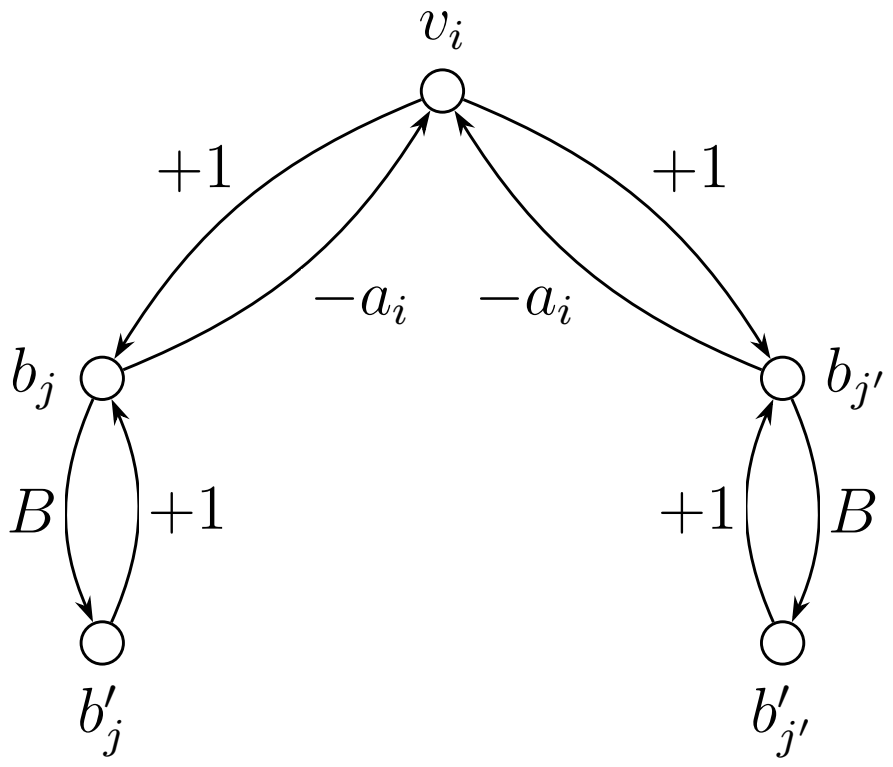

Let $\mathcal{I}=\langle a_1,\ldots,a_n; S_1,\ldots,S_n; k,B\rangle$
be an instance of \textsc{Generalized Unary Bin Packing}
such that $\sum_{i=1}^{n}a_i=kB$, all $a_i$ and $B$ are positive, and the Item-Bin graph $H$ is simple.

We first give a construction where each arc value is an integer given in unary; we later show how to modify the construction such
that all arc values are in $\{-1, 1\}$.

For each bin $j$, we have two vertices $b_j$ and $b'_j$, and for every
item $i$ of weight~$a_i$, we have one vertex $v_i$.
We then add the following arcs:
\begin{itemize}
    \item an arc $(b_j,b'_j)$ of value $B$ and an arc $(b'_j,b_j)$ of value $1$ for each $j$;
    \item if $j\in S_i$ (i.e., item $i$ with weight $a_i$ can be placed in the $j$th bin), an arc $(b_j,v_i)$ with value $-a_i$
    and an arc $(v_i,b_j)$ with value $1$.
\end{itemize}

See \cref{fig:hedonic}. The underlying undirected graph $G'$ of $G$ is isomorphic to the graph obtained from the Item-Bin graph $H$ of $\mathcal{I}$ by attaching a pendant vertex $b'_j$ to each bin vertex $b_j$ and subdividing each edge in $H$ with a vertex $v_i$ representing an item. 
Each item vertex can be introduced in a copy of a bag containing its two allowed bins, and each helper in a copy of a bag containing its bin.
Thus, either width increases by at most~$1$.

\begin{claim}
The GUBP instance has a solution if and only if the constructed graph has a connected Nash-stable partition.
\end{claim}

\begin{claimproof}[Proof of Claim]
Suppose that the GUBP instance has a solution $f$. Then we take coalitions with $b_j$, $b'_j$ and all vertices representing items placed in bin $j$, for each bin~$j$.
These coalitions are connected, and the resulting partition is Nash-stable. 
Indeed, each $b_j$ has utility
$B-\sum_{f(i)=j}a_i=0$.
Since $b'_j$ belongs to its current coalition,
$b_j$ can obtain utility at most zero by joining any other
coalition, and zero by becoming a singleton.
Thus, $b_j$ cannot strictly improve its utility by moving. Each $v_i$ has utility~$1$ and can obtain at most~$1$ in any other coalition or zero by becoming a singleton. Each $b'_j$ has utility $1$, which is its maximum possible utility, so it cannot improve by moving. Thus, the resulting partition is Nash-stable.

Conversely, suppose that there is a connected Nash-stable partition $\mathcal{P}$.
First, each $b'_j$ must be in a coalition with $b_j$, since otherwise $b'_j$ can improve its utility from zero to $1$ by joining the coalition of $b_j$.
If an item vertex $v_i$ is not in a coalition containing any $b_j$ with $j\in S_i$, it can join a neighboring coalition and increase its utility from zero to at least~$1$.
Thus, each item vertex $v_i$ is in a coalition with some $b_j$ with $j\in S_i$.

For each item $i$, let $c_i$ count the bin vertices adjacent to $v_i$ in the coalition of $v_i$. Then $c_i\ge 1$.
Since $b'_j\in\mathcal{P}(b_j)$, we have
\[
\mathtt{util}_{\mathcal{P}}(b_j)
=B-\sum_{\substack{i:\ j\in S_i\\v_i\in\mathcal{P}(b_j)}}a_i.
\]
If $c_i\ge 2$ for some item $i$, then
\[
\sum_{j=1}^{k}\mathtt{util}_{\mathcal{P}}(b_j)
=kB-\sum_{i=1}^{n}c_i a_i
<kB-\sum_{i=1}^{n}a_i=0.
\]
Some bin vertex would have negative utility and could improve by becoming a singleton, contradicting Nash stability.
Thus, $c_i=1$ for every $i$.
Define $f(i)=j$ for the unique $j\in S_i$ with $b_j\in\mathcal{P}(v_i)$.
Since $\mathcal{P}$ is Nash-stable, $\mathtt{util}_{\mathcal{P}}(b_j)=B-\sum_{f(i)=j}a_i\ge 0$ for every $j$.
These utilities sum to $kB-\sum_{i=1}^{n}a_i=0$, so $\sum_{f(i)=j}a_i=B$ for every bin $j$.

Hence, $f$ is a solution to the GUBP instance.
\end{claimproof}

The reduction shows that the problem is XNLP/XALP-hard when parameterized by pathwidth/treewidth, respectively, even if the weights are encoded in unary.
Following the transformation of \cite[Theorem 12]{HanakaL22}, replace each arc $(u,v)$ by $|w(u,v)|$ directed paths $u,x_{\ell},v$ with new internal vertices, assigning weights $\sgn(w(u,v))$ and $1$ to $(u,x_{\ell})$ and $(x_{\ell},v)$, respectively.
Each $x_{\ell}$ must be in the same coalition as $v$ in any Nash-stable partition, since its only outgoing arc is $(x_{\ell},v)$ of weight $1$.
Conversely, place each $x_{\ell}$ in the coalition of $v$. Each $x_{\ell}$ then has maximum utility $1$.
The new vertices replacing $(u,v)$ contribute $|w(u,v)|\sgn(w(u,v))=w(u,v)$ to the utility of $u$ when $u$ and $v$ are in the same coalition, and zero otherwise.
Hence, the utility of each original vertex $u$ is preserved, both in the current coalition of $u$ and after $u$ moves to another coalition or becomes a singleton.
Thus, the original graph has a connected Nash-stable partition if and only if the transformed graph does.
Indeed, internal arcs are replaced by paths within their coalition, new vertices for external arcs attach to their targets, and contracting each $x_{\ell}$ into $v$ recovers the original coalitions.

Both constructions have polynomial size and use logarithmic workspace, since the weights are unary and only a constant number of indices and counters are needed.
Since this transformation does not increase the pathwidth or treewidth of the graph by more than $1$, the hardness result holds even if all arc values are in $\{-1,1\}$.
\end{proof}

A partition is \emph{maximum egalitarian} if it maximizes the minimum utility of all vertices~\cite{AzizBS13,prima/HanakaKMO19}. We consider the corresponding decision problem.

\begin{theorem}\label{thm:hedonic:egal}
Given a directed graph $G$ with arc weights in unary and an integer $q$,
determining whether there exists a partition such that the minimum utility of any vertex is at least $q$ is XNLP/XALP-complete when parameterized by pathwidth/treewidth, respectively, even if $q=1$ and all arc values are in $\{-1,1\}$.
\end{theorem}
\begin{proof}
For membership, we adapt the dynamic program of Hanaka et al.~\cite{prima/HanakaKMO19}.
A state assigns a coalition label from $\{1, \dots, |V(G)|\}$ to each bag vertex and records its total outgoing weight to forgotten vertices with the same label.
The utility threshold is checked when a vertex is forgotten.
With unary arc values, the general membership argument applies.

In the graph $G$ constructed in the proof of \cref{thm:hedonic:Nash}, we replace the weight of arc $(b_j,b'_j)$ with $B+1$ for each bin $j$.
A GUBP solution gives the same partition as in that proof, in which every vertex now has utility $1$.

Conversely, suppose that there is a partition $\mathcal{P}$ such that the minimum utility of any vertex is at least $1$.
For $b'_j$ to have utility at least $1$, it 
 must be in the same coalition as $b_j$; for each $v_i$ to have utility at least $1$, it must be in the same coalition as at least one $b_j$ with $j\in S_i$.
Let $c_i\ge1$ count the indices $j\in S_i$ with $b_j\in\mathcal{P}(v_i)$.
Using $\sum_i a_i=kB$, we obtain
\[
0\le \sum_{j=1}^{k}\bigl(\mathtt{util}_{\mathcal{P}}(b_j)-1\bigr)
=kB-\sum_{i=1}^{n}c_i a_i\le0.
\]
Since all $a_i>0$, equality forces $c_i=1$ for every $i$ and $\mathtt{util}_{\mathcal{P}}(b_j)=1$ for every $j$.
Define $f(i)=j$ for the unique $j\in S_i$ with $b_j\in\mathcal{P}(v_i)$.
Then each bin $j$ receives total weight $\sum_{f(i)=j}a_i=B+1-\mathtt{util}_{\mathcal{P}}(b_j)=B$, so $f$ is a GUBP solution.

The transformation to arc values in $\{-1,1\}$ from \cref{thm:hedonic:Nash} also applies: minimum utility at least $1$ forces each new $x_{\ell}$ to be in the coalition of $v$, and placing it there preserves all original utilities and gives $x_{\ell}$ utility $1$.
This completes the proof.
\end{proof}


\subsection{Unary Weighted Vertex Integrity}
In this section, we show XNLP- and XALP-completeness for \textsc{Unary Weighted Vertex Integrity} for parameters pathwidth and treewidth. In our proof, we adapt the reduction of Gima et al.~\cite[Theorem~4.5]{GimaHKMOO25} by keeping only the connectors for the two allowed bins of each item. Thus, each item gadget is a triangle and exactly one connector per item will be deleted.

For a vertex-weighted graph $G=(V,E)$ with a weight function $w \colon V\to \mathbb{N}$, the \emph{weighted vertex integrity} of $G$ is at most $\ell$ if there exists a vertex set $W$ such that $w(W) + \max_{C\in \texttt{cc}(G[V\setminus W])} w(V(C))\le \ell$, where $w(V')$ denotes the sum of the weights of vertices in a vertex set $V'$ and $\texttt{cc}(G')$ denotes the set of connected components of a graph $G'$.
For a fixed choice of $W$, we say that a vertex is \emph{deleted} if it belongs to $W$.
In the \textsc{Unary Weighted Vertex Integrity} problem, given a vertex-weighted graph $G=(V,E)$ where weights are encoded in unary and an integer $\ell$, the goal is to determine whether the weighted vertex integrity of $G$ is at most $\ell$.

\begin{theorem}\label{thm:wvi}
\textsc{Unary Weighted Vertex Integrity} is XNLP-complete parameterized by pathwidth and XALP-complete parameterized by treewidth.
\end{theorem}

\begin{proof}
For membership, a state records the deleted bag vertices, the partition of the remaining bag vertices into current components
and their weights, the total deleted weight, and the maximum weight of a completed component.
At the root, the sum of the last two quantities must be at most $\ell$.
These states satisfy the general membership argument.

Let $\mathcal{I} = \langle a_{1}, \dots, a_{n}; S_{1}, \dots, S_{n}; k, B \rangle$ be an instance of \textsc{Generalized Unary Bin Packing} with $\sum_{i \in [n]} a_{i} = k B$ and $|S_{i}| = 2$ for all $i \in [n]$.
Multiplying all item sizes and $B$ by $n + 1$ preserves the solutions and the Item-Bin graph, so we may assume that $B > n$ and $a_{i} \ge 2$ for every $i \in [n]$.
We construct an instance of \textsc{Unary Weighted Vertex Integrity} as follows.
First, we create a vertex $b_j$ with weight $2B$ for each bin.
For each item $i$, we create a clique consisting of three vertices $v^{(1)}_i, v^{(2)}_i, v^{(3)}_i$. The vertex $v^{(1)}_i$ has weight $a_i-1$, and vertices $v^{(2)}_i, v^{(3)}_i$ have weight $1$. 
Then, for each $i \in [n]$ with $S_i = \{j_1, j_2\}$, we connect the vertices $b_{j_1}$ and $b_{j_2}$ to $v^{(2)}_i$ and $v^{(3)}_i$, respectively.
Finally, we add an isolated vertex $x$ with weight $3B$.
Let $G=(V,E)$ be the constructed graph (see \cref{fig:wvi}).

For each item, add its three gadget vertices to a copy of a bag containing the two allowed bins.
The isolated vertex $x$ uses a separate singleton bag.
Thus, either width increases by at most three.

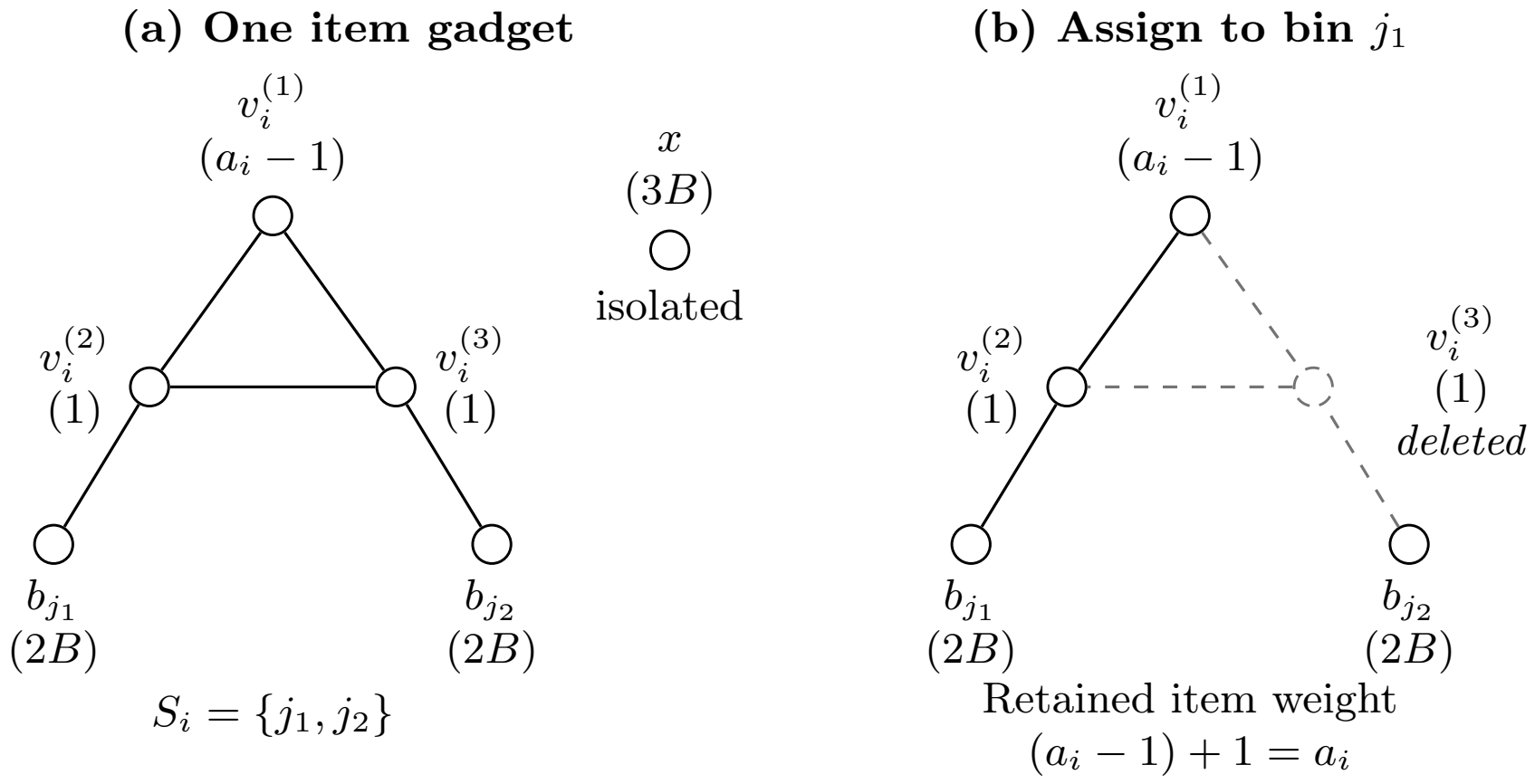
\begin{figure}[h]
    \centering

\begin{tikzpicture}[
    x=1cm, y=1cm,
    vertex/.style={circle, draw=black, fill=white, line width=0.55pt,
        minimum size=2.8mm, inner sep=0pt, outer sep=0.3pt},
    removed vertex/.style={vertex, draw=black!55, densely dashed},
    edge/.style={line width=0.6pt},
    removed edge/.style={edge, dashed, draw=black!55},
    vertex label/.style={font=\small, align=center, inner sep=0pt},
    panel title/.style={font=\small\bfseries, anchor=center},
    note/.style={font=\small, align=center, anchor=center}
]

\begin{scope}
    \node[panel title] at (2.15,3.75) {(a) One item gadget};

    \node[vertex] (wvi-a-left) at (0,0) {};
    \node[vertex] (wvi-a-right) at (3.2,0) {};
    \node[vertex] (wvi-a-two) at (0.7,1.15) {};
    \node[vertex] (wvi-a-three) at (2.5,1.15) {};
    \node[vertex] (wvi-a-one) at (1.6,2.4) {};
    \node[vertex] (wvi-a-isolated) at (4.5,2.15) {};

    \draw[edge] (wvi-a-left) -- (wvi-a-two);
    \draw[edge] (wvi-a-right) -- (wvi-a-three);
    \draw[edge] (wvi-a-one) -- (wvi-a-two) -- (wvi-a-three) -- (wvi-a-one);

    \node[vertex label, anchor=north] at (0,-0.25) {$b_{j_{1}}$\\$(2B)$};
    \node[vertex label, anchor=north] at (3.2,-0.25) {$b_{j_{2}}$\\$(2B)$};
    \node[vertex label, anchor=east] at (0.42,1.2) {$v_{i}^{(2)}$\\$(1)$};
    \node[vertex label, anchor=west] at (2.78,1.2) {$v_{i}^{(3)}$\\$(1)$};
    \node[vertex label, anchor=south] at (1.6,2.65) {$v_{i}^{(1)}$\\$(a_{i} - 1)$};
    \node[vertex label, anchor=south] at (4.5,2.4) {$x$\\$(3B)$};
    \node[note] at (4.5,1.75) {isolated};

    \node[note] at (1.6,-1.25) {$S_{i} = \{j_{1}, j_{2}\}$};
\end{scope}

\begin{scope}[xshift=6.7cm]
    \node[panel title] at (1.6,3.75) {(b) Assign to bin $j_{1}$};

    \node[vertex] (wvi-b-left) at (0,0) {};
    \node[vertex] (wvi-b-right) at (3.2,0) {};
    \node[vertex] (wvi-b-two) at (0.7,1.15) {};
    \node[removed vertex] (wvi-b-three) at (2.5,1.15) {};
    \node[vertex] (wvi-b-one) at (1.6,2.4) {};

    \draw[edge] (wvi-b-left) -- (wvi-b-two) -- (wvi-b-one);
    \draw[removed edge] (wvi-b-right) -- (wvi-b-three);
    \draw[removed edge] (wvi-b-one) -- (wvi-b-three) -- (wvi-b-two);

    \node[vertex label, anchor=north] at (0,-0.25) {$b_{j_{1}}$\\$(2B)$};
    \node[vertex label, anchor=north] at (3.2,-0.25) {$b_{j_{2}}$\\$(2B)$};
    \node[vertex label, anchor=east] at (0.42,1.2) {$v_{i}^{(2)}$\\$(1)$};
    \node[vertex label, anchor=west] at (3.08,1.2)
        {$v_{i}^{(3)}$\\$(1)$\\\textit{deleted}};
    \node[vertex label, anchor=south] at (1.6,2.65) {$v_{i}^{(1)}$\\$(a_{i} - 1)$};

    \node[note] at (1.6,-1.35)
        {Retained item weight\\$(a_{i} - 1) + 1 = a_{i}$};
\end{scope}

\end{tikzpicture}
    \caption{The reduction to \textsc{Unary Weighted Vertex Integrity}.
    Vertex weights are shown in parentheses below the vertex names.
    (a) The gadget for an item $i$ with $S_{i} = \{j_{1}, j_{2}\}$, together with the isolated vertex $x$.
    (b) Assigning item $i$ to bin $j_{1}$ deletes $v_{i}^{(3)}$; the remaining item vertices have total weight $a_{i}$.
    The dashed vertex and its incident edges are deleted.
    Only the edges of this item gadget are shown.}
    \label{fig:wvi}
\end{figure}

To complete the proof, we show that $\mathcal{I}$ is a yes-instance if and only if the weighted vertex integrity of $G$ is at most $3B+n$.
If $\mathcal{I}$ is a yes-instance, there exists an assignment $f \colon \{1,\ldots, n\} \to \{1, \ldots, k\}$ such that for all $i\in [1,n]$: $f(i)\in S_i$, and for all $j\in [1,k]$: $\sum_{f(i)=j} a_i = B$.
For each item $i$, as $|S_i|=2$, there exists exactly one bin $j \in S_i$ that is not chosen (i.e., $f(i) \neq j$). Without loss of generality, assume that $v^{(3)}_i$ is the vertex connected to $b_j$.
We define $W = \{v^{(3)}_i\mid i\in [n]\}$. By definition, $|W|=n$.
We show that each connected component of $G[V\setminus W]$ has weight at most $3B$, which implies that the weighted vertex integrity of $G$ is at most $3B+n$.
Clearly, the component $\{x\}$ has weight $3B$. We observe that each other component contains exactly one vertex $b_j$ corresponding to a bin, since $v^{(3)}_i$ is contained in $W$ for every $i$. The vertex set of the connected component containing $b_j$ is $\{v^{(1)}_i, v^{(2)}_i \mid f(i) = j\}\cup \{b_j\}$. Thus, the weight is $\sum_{f(i) = j} (a_i - 1 + 1) + 2B = 3B$. Consequently, every connected component of $G[V\setminus W]$ has weight $3B$. As $|W|=n$ and each vertex in $W$ has weight $1$, the weighted vertex integrity of $G$ is at most $3B+n$.

Conversely, suppose that the weighted vertex integrity of $G$ is at most $3B+n$. Let $W$ be a vertex set such that $w(W) + \max_{C\in \texttt{cc}(G[V\setminus W])} w(V(C))\le 3B+n$. 
Since $w(x) = 3B$, $w(b_{j}) = 2B$ for every $j$, and $B > n$, deleting $x$ or any $b_{j}$ would make the objective at least $5B > 3B + n$. Thus, $W$ contains none of these vertices and $w(W) \le n$. Moreover, every connected component of $G[V \setminus W]$ must contain at most one of $x$ and the $b_{j}$'s, since $x$ is isolated and $4B > 3B + n$.
Therefore, for each $i\in \{1,\ldots, n\}$, at least one of $v^{(2)}_i$ and $v^{(3)}_i$ is contained in $W$. 
As $w(W) \le n$, exactly one of $v_{i}^{(2)}$ and $v_{i}^{(3)}$ is contained in $W$ for each $i$, no other vertex is deleted, and $w(W) = n$.
Then, each $v^{(1)}_i$ belongs to a connected component together with some $b_j$. Let $B_j = \{i \mid v^{(1)}_i\in V(C_j)\}$ where $C_j$ is the connected component that contains $b_j$. Since $w(V(C_j))\le 3B$, we have $w(V(C_j)\setminus \{b_j\}) = \sum_{i\in B_j} (a_i - 1 + 1) = \sum_{i\in B_j}a_i\le B$. Define $f(i) = j$ if $i\in B_j$. Then $f$ satisfies that $f(i)\in S_i$ for all $i\in [1,n]$ and $\sum_{f(i)=j} a_i \le B$ for all $j\in [1,k]$. 
Since the total item size is $kB$, every bin receives total size exactly $B$.

Everything can be done in logspace, and thus the theorem follows.
\end{proof}


\subsection{Spanning Tree Congestion}
\label{subsection:spanningtreecongestion}

Given a spanning tree $T = (V, F)$ of a connected undirected graph $G = (V, E)$ and an edge $e \in F$,
the \emph{congestion} $\cng_{G,T}(e)$ of $e$ is the number of edges $\{x, y\} \in E$
for which the unique path in $T$ from $x$ to $y$ traverses the edge $e$. 
The \emph{congestion} of $T$ is the maximum congestion of its edges,
and the \emph{spanning tree congestion} $\stc(G)$ of $G$ is the minimum congestion of a spanning tree of $G$.
In the {\STC} problem, we are given a connected undirected graph $G$, and an integer $t$, and ask if $\stc(G) \le t$.

Lampis et al.~\cite[Theorem~1]{LampisMNOVV25} showed that {\STC} is W[1]-hard parameterized by treewidth, and even by several stronger parameters.
We strengthen the treewidth result to XALP-completeness and establish XNLP-completeness for pathwidth by adapting their reduction from \textsc{Unary Bin Packing} to \textsc{Generalized Unary Bin Packing}.

\begin{theorem}
\label{thm:stc}
{\STC} is XNLP-complete parameterized by pathwidth and XALP-complete parameterized by treewidth.
\end{theorem}

\paragraph*{Membership.}
In the dynamic program of Lampis et al.~\cite[Section~4.1]{LampisMNOVV25}, a state records a skeleton tree on $O(w + 1)$ vertices,
labels distinguishing the processed, current, and unprocessed parts, and a congestion counter at most $|E|$ for each skeleton edge.
These states satisfy the general membership argument.

\paragraph*{Edge weights.}
In the remainder of the proof, we construct an edge weighted graph.
The congestion of an edge weighted graph is defined similarly as for an unweighted graph
--- we count total weights of edges instead of the number. 
It is easy to see that the weighted instances constructed below can be transformed to unweighted instances with the same congestion threshold, 
by replacing each edge of weight $c$ by $c$ internally vertex-disjoint paths of length~$2$ (see e.g., \cite{BodlaenderFGOL12}) 
--- this construction increases the treewidth and pathwidth of a graph by at most~$1$.

\paragraph*{Construction.}
Let $\mathcal{I} = \langle a_{1}, \dots, a_{n}; S_{1}, \dots, S_{n}; k, B \rangle$ be an instance of
\textsc{Generalized Unary Bin Packing} with $\sum_{i \in [n]} a_{i} = k B$ and $|S_{i}| = 2$ for every $i \in [n]$.
For each $i \in [n]$, take a path $P_{i} = (V_{i}, E_{i})$ on $a_{i}$ vertices.
We set $t = 2(k + 1)B + 1$ and construct an edge-weighted graph $G = (V, E; \wt)$ as follows.
\begin{enumerate}
  \item Take the disjoint union of the paths $P_{i}$ for $i \in [n]$.
  \item Add a vertex set $U = \{u_{j} \mid j \in [k]\}$.
  For each $i \in [n]$ and $j \in S_{i}$, add all edges between $V_{i}$ and $u_{j}$.
  \item Add a vertex set $W = \{w_{i} \mid i \in [n]\}$.
  For each $i \in [n]$, add all edges between $w_{i}$ and $V_{i}$.
  \label{itm:stc-construction-diff}
  \item Add a vertex $r$ adjacent to all vertices of $U \cup W$.
  \item Set $\wt(\{r, u_{j}\}) = t - B - \sum_{i \in [n], \, j \in S_{i}} a_{i}$ for $j \in [k]$,
  $\wt(\{r, w_{i}\}) = t - a_{i}$ for $i \in [n]$,
  and $\wt(e) = 1$ for all other edges.
\end{enumerate}
Since $\sum_{i \in [n], \, j \in S_{i}} a_{i} \le kB$ and $a_{i} \le kB$, 
every edge incident to $r$ has weight at least $t - (k + 1)B = (t + 1)/2 > t/2$.

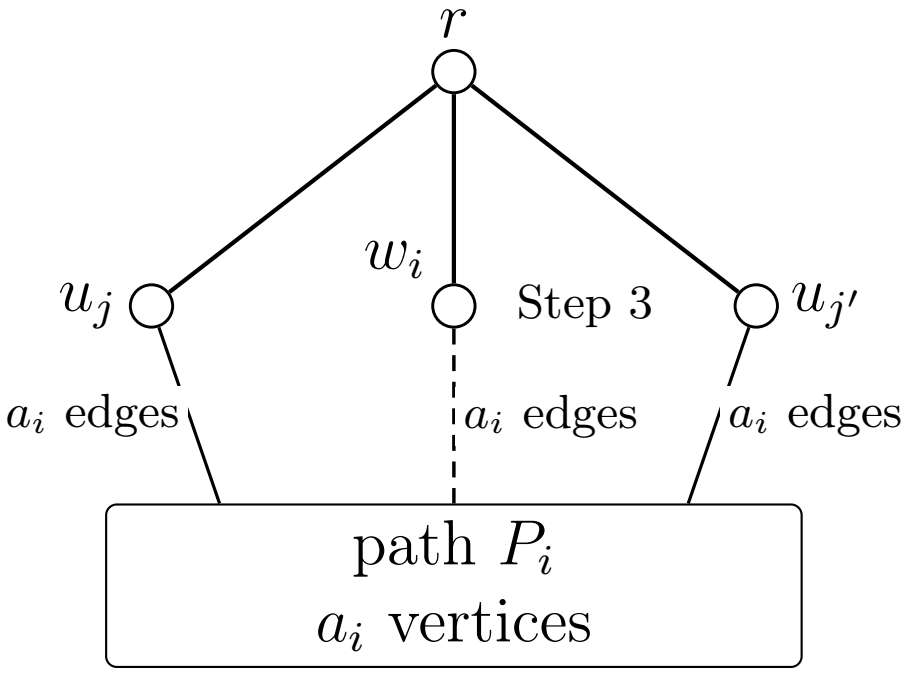
\begin{figure}[h]
    \centering

\begin{tikzpicture}[
    x=1cm, y=1cm,
    font=\normalsize,
    stc vertex/.style={circle, draw=black, fill=white,
        line width=0.55pt, minimum size=2.8mm, inner sep=0pt},
    stc root edge/.style={line width=0.8pt},
    stc fan/.style={line width=0.6pt},
    stc added/.style={line width=0.65pt, densely dashed},
    stc edge label/.style={fill=white, inner sep=1.5pt, font=\small},
    every label/.style={inner sep=2pt, font=\normalsize}
]
    \node[stc vertex, label=above:{$r$}] (stc-r) at (0,2.35) {};
    \node[stc vertex, label=left:{$u_{j}$}] (stc-uj) at (-2,0.8) {};
    \node[stc vertex, label=above left:{$w_{i}$}]
        (stc-wi) at (0,0.8) {};
    \node[stc vertex, label=right:{$u_{j'}$}] (stc-ujp) at (2,0.8) {};
    \node[anchor=west, font=\small] at (0.3,0.8) {Step 3};

    \node[draw, rounded corners=2pt, minimum width=4.6cm,
          minimum height=0.85cm, align=center, inner sep=3pt]
        (stc-path) at (0,-1.05) {path $P_{i}$\\$a_{i}$ vertices};

    \draw[stc root edge] (stc-r) -- (stc-uj);
    \draw[stc root edge] (stc-r) -- (stc-wi);
    \draw[stc root edge] (stc-r) -- (stc-ujp);
    \draw[stc fan] (stc-uj) --
        node[stc edge label, midway, left] {$a_{i}$ edges}
        ($(stc-path.north)+(-1.55,0)$);
    \draw[stc added] (stc-wi) --
        node[stc edge label, midway, right] {$a_{i}$ edges}
        (stc-path.north);
    \draw[stc fan] (stc-ujp) --
        node[stc edge label, midway, right] {$a_{i}$ edges}
        ($(stc-path.north)+(1.55,0)$);

    \node[align=center, anchor=south, font=\small]
        at (6.4,1.05)
        {Contribution of item $i$ to \\ the fundamental cut of $\{r, u_{j}\}$};
    \node[anchor=north, inner sep=0pt, font=\small] at (6.4,0.8) {%
        \setlength{\tabcolsep}{3pt}
        \begin{tabular}{@{}lcc@{}}
          & \shortstack{$i$ assigned\\to $j$}
          & \shortstack{$i$ assigned\\to $j'$} \\
          \hline
          With $w_{i}$ & $2a_{i}$ & $a_{i}$ \\
          Without $w_{i}$ & $a_{i}$ & $a_{i}$
        \end{tabular}%
    };
\end{tikzpicture}
    \caption{The local gadget for an item $i$ with $S_{i} = \{j, j'\}$.
    The box represents the path $P_{i}$; each link from a hub to the box represents
    all $a_{i}$ edges from that hub to $V_{i}$.
    The vertex $w_{i}$ and its dashed link to $P_{i}$ are added in Step 3.
    Root edges have the weights specified in the construction, and all other
    edges have weight $1$.
    The table gives the contribution of item $i$ to the fundamental cut of
    the tree edge $\{r, u_{j}\}$ in the intended spanning tree.}
    \label{fig:stc}
\end{figure}

The construction follows Lampis et al.~\cite[Theorem~1]{LampisMNOVV25}, with Step~\ref{itm:stc-construction-diff} added to make the congestion record the bin load when each item has only two allowed bins. See \cref{fig:stc}.
In the intended spanning tree, assigning item $i$ to an allowed bin $j \in S_{i}$ makes it contribute $2a_{i}$ edges to the fundamental cut of the tree edge $\{r, u_{j}\}$ (to $w_{i}$ and the other allowed bin),
whereas assigning it to the other bin contributes $a_{i}$.
Without $w_{i}$, both contributions would be $a_{i}$, so this cut would not distinguish how much total item size was assigned to bin $j$.
The original construction needs no such vertices: each item vertex is adjacent to all $k \ge 3$ bin vertices, giving the distinct contributions $(k - 1)a_{i}$ and $a_{i}$.

\begin{lemma}
\label{lem:stc-width}
If the Item-Bin graph of $\mathcal{I}$ has pathwidth (treewidth, resp.) at most $w$, 
then $G$ has pathwidth (treewidth, resp.) at most $w + 4$.
\end{lemma}
\begin{proof}
Add $r$ to every bag of the supplied decomposition.
For each item $i$, sweep along $P_{i}$ in copies of a bag containing its two allowed bins,
keeping $w_{i}$ and at most two consecutive vertices of $P_{i}$.
Thus, each bag contains at most four additional vertices.
\end{proof}

\begin{lemma}
\label{lem:stc-forward}
If $\mathcal{I}$ is a yes-instance of \textsc{Generalized Unary Bin Packing}, then $\stc(G) \le t$.
\end{lemma}

\begin{proof}
Let $(A_{1}, \dots, A_{k})$ be a partition of $[n]$ such that
$\sum_{i \in A_{j}} a_{i} = B$ and $j \in S_{i}$ whenever $i \in A_{j}$.
We construct a spanning tree $T$ of $G$ by taking all edges from $r$ to $U \cup W$ and
all edges from $V_{i}$ to $u_{j}$ for each $i \in A_{j}$.

Each $v \in V_{i}$ is a leaf of $T$, and thus
its incident tree edge has congestion $\deg_{G}(v) = |S_{i}| + \deg_{P_{i}}(v) + 1 \le 2 + 2 + 1 < t$.
Each $w_{i} \in W$ is a leaf as well, and the edge $\{r, w_{i}\}$ has congestion $\wt(\{r, w_{i}\}) + a_{i} = t$.

For each $u_{j} \in U$, let $X_{j}$ be the vertex set of the component containing $u_{j}$ after deleting the edge $\{r, u_{j}\}$ from $T$.
By the construction, it follows that $X_{j} = \{u_{j}\} \cup \bigcup_{i \in A_{j}} V_{i}$.
Each item assigned to $j$ contributes $2a_{i}$ to this cut,
and each other item allowed in $j$ contributes $a_{i}$.
Together with the weight of $\{r, u_{j}\}$, this gives
\[
  \cng_{G,T}(\{r, u_{j}\})
  = \sum_{i \in A_{j}} 2 a_{i}
  + \sum_{i \in [n] \setminus A_{j}, \, j \in S_{i}} a_{i}
  + \left(t-B-\sum_{i \in [n], \, j \in S_{i}} a_{i}\right)
  = t.
\]
Hence, every tree edge has congestion at most $t$.
\end{proof}

\begin{lemma}
\label{lem:stc-reverse}
If $\stc(G) \le t$,
then $\mathcal{I}$ is a yes-instance of \textsc{Generalized Unary Bin Packing}.
\end{lemma}
\begin{proof}
Let $T$ be a spanning tree of $G$ with congestion at most $t$.
We first show that for each $x \in U \cup W$, $\{r, x\} \in E(T)$.
Suppose to the contrary that $\{r, x\} \notin E(T)$ for some $x \in U \cup W$.
Observe that the $r$--$x$ path $P$ in $T$ first visits some $x' \in (U \cup W) \setminus \{x\}$; i.e., $P = (r, x', \dots, x)$.
This implies that $\cng_{G,T}(\{r, x'\}) \ge \wt(\{r,x'\}) + \wt(\{r,x\}) > t/2 + t/2 = t$, a contradiction.

Next we show that for each $i \in [n]$,
there exists exactly one index $j \in [k]$ such that
at least one vertex in $V_{i}$ is adjacent to $u_{j}$ in $T$.

\begin{claim}
\label{clm:disjoint-union_partition_sub}
For every $i \in [n]$, $|N_{T}(V_{i}) \cap (U \cup W)| = 1$.
\end{claim}
\begin{claimproof}
Since $T$ is a spanning tree, $N_{T}(V_{i}) \cap (U \cup W) \ne \emptyset$.
Suppose to the contrary that $|N_{T}(V_{h}) \cap (U \cup W)| \ge 2$ for some $h \in [n]$.
Since $V_{h}$ induces a connected subgraph of $G$
and all edges between $r$ and $U \cup W$ are included in $T$,
there is at least one edge $e_{h} \in E_{h}$ such that the detour for $e_{h}$ in $T$ contains $r$.
Let $R = \sum_{x \in U \cup W} \cng_{G,T}(\{r, x\})$.
Since each edge of $T$ has congestion at most~$t$, we have $R \le (k+n)t$.
The edge $e_{h}$ contributes~$2$ to $R$ as its detour passes through two edges incident to $r$.
Each edge $\{r, x\}$ with $x \in U \cup W$ contributes $\wt(\{r, x\})$ to $R$.
Now, let $v \in V_{i}$ for $i \in [n]$ with $S_{i} = \{j,j'\}$,
and let $x_{v} \in \{w_{i}, u_{j}, u_{j'}\}$ be the vertex that appears in the $v$--$r$ path $P_{v,r}$ in $T$.
Since $\{r, x\} \in E(T)$ for each $x \in \{w_{i}, u_{j}, u_{j'}\}$, such $x_{v}$ is unique and $x_{v}$ appears right before $r$ in $P_{v,r}$.
Observe that for each $x \in \{w_{i}, u_{j}, u_{j'}\} \setminus \{x_{v}\}$,
the detour for $\{v, x\} \in E$ in $T$ consists of $P_{v,r}$ and $x$,
where $x$ appears right after $r$.
This detour contributes~$1$ to the congestion of each of the edges $\{r, x_{v}\}$ and $\{r, x\}$.
The discussion so far implies a contradiction $R > (k+n)t$ as follows:
\begin{align*}
  R
  &\ge 2 + \sum_{j \in [k]} \wt(\{r, u_{j}\}) + \sum_{i \in [n]} \wt(\{r, w_{i}\}) + \sum_{v \in \bigcup_{i \in [n]} V_{i}} 4 
  \\
  &= 2 + \sum_{j \in [k]} \left(t-B-\sum_{i \in [n], \, j \in S_{i}} a_{i}\right) + \sum_{i \in [n]} (t-a_{i}) + 4kB 
  \\
  &= (k+n)t+ 2 + 2kB-\sum_{j \in [k]}\sum_{i \in [n], \, j \in S_{i}} a_{i}
  \\
  &= (k+n)t+ 2 + 2kB - 2kB,
\end{align*}
where the last equality holds since $|S_{i}| = 2$ for $i \in [n]$.
\end{claimproof}

\begin{claim}
\label{clm:disjoint-union_partition}
For all $i \in [n]$, there exists $j \in [k]$
such that $N_{T}(V_{i}) \cap U = \{u_{j}\}$.
\end{claim}
\begin{claimproof}
By \cref{clm:disjoint-union_partition_sub}, it suffices to show that for $i \in [n]$,
the 
unique element of $N_{T}(V_{i}) \cap (U \cup W)$ belongs to $U$.
Suppose to the contrary that $N_{T}(V_{i}) \cap (U \cup W) = \{w_{i}\}$ for some $i$.
Let $S_{i} = \{j,j'\}$.
We can see that $\cng_{G,T}(\{r, w_{i}\}) = \wt(\{r, w_{i}\}) + |E(V_{i}, \{u_{j}, u_{j'}\})| = t - a_{i} + 2a_{i} > t$.
\end{claimproof}
 
For $j \in [k]$, let $A_{j} = \{i \mid \exists v \in V_{i}, \, \{v, u_{j}\} \in E(T)\}$.
\cref{clm:disjoint-union_partition} implies that $(A_{1}, \dots, A_{k})$ is a partition of $[n]$, and $j \in S_{i}$ whenever $i \in A_{j}$, since $u_{j}$ has a neighbor in $V_{i}$ only if $j \in S_{i}$.
In particular, the vertex set of the component containing $u_{j}$ after deleting the edge $\{r, u_{j}\}$ from $T$ is $\{u_{j}\} \cup \bigcup_{i \in A_{j}} V_{i}$.
This implies that
\begin{align*}
  \cng_{G,T}(\{r, u_{j}\})
  &= \sum_{i \in A_{j}} 2 a_{i}
  + \sum_{i \in [n] \setminus A_{j}, \, j \in S_{i}} a_{i}
  + \left(t-B-\sum_{i \in [n], \, j \in S_{i}} a_{i}\right) \\
  &=
  t-B + \sum_{i \in A_{j}} a_{i}.
\end{align*}
Now the assumption $\cng_{G,T}(\{r, u_{j}\}) \le t$ implies that $\sum_{i \in A_{j}} a_{i} \le B$.
Since $\sum_{i \in [n]} a_{i} = kB$, we have $\sum_{i \in A_{j}} a_{i} = B$ for every $j \in [k]$.
\end{proof}

The construction, the transformation of the supplied decomposition, and the reduction to the unweighted case all can be done in logarithmic space.
Together with the two correctness lemmas (\cref{lem:stc-forward,lem:stc-reverse}) and the width upper bounds (\cref{lem:stc-width}), 
this gives the required parameterized log-space reductions and completes the proof of \cref{thm:stc}.


\section{Conclusions}
\label{section:conclusions}
In this paper, we considered the natural generalization of \textsc{Bin Packing}
where each item has just a subset of bins that it is allowed to be placed in, 
and where each item size is given in unary. This problem, which we call
\textsc{Generalized Unary Bin Packing}, can be shown to be complete for
the class XNLP (respectively, XALP) when each item can be placed in exactly two bins, and we use the pathwidth (respectively, treewidth) of the associated graph as parameter.

Then, we have shown that for a variety of graph problems, the existing
W[1]-hardness proofs that are based upon reductions from \textsc{Unary Bin Packing}, can be easily changed to XNLP- or XALP-hardness proofs with
reductions from \textsc{Generalized Unary Bin Packing}; with the pathwidth or
treewidth of the input graphs as parameter.

We think that the main contribution of this paper is methodological --- the introduction of
\textsc{Generalized Unary Bin Packing} with the additional XNLP-completeness and XALP-completeness gives us a tool to obtain
\emph{simple} XNLP-completeness and XALP-completeness proofs, where so far, only
W[1]-hardness was known.
In the paper, we gave a large number of such examples of simple proofs.

We expect that the proof method is applicable to several other problems. One class of examples where
reductions from \textsc{Generalized Unary Bin Packing} are likely to give more XNLP- and XALP-hardness results is \textsc{$(\sigma,\rho)$-Domination} problems, first defined by Telle~\cite{Telle1994}.
For a graph $G = (V,E)$ and subsets $\sigma, \rho \subseteq \mathbb{N}$ of non-negative integers, a vertex set $S \subseteq V$ is a $(\sigma, \rho)$-dominating set if $|N_G(v) \cap S| \in \sigma$ for every $v \in S$ and $|N_G(v) \cap S| \in \rho$ for every $v \in V \setminus S$. 
In 2010, Chapelle~\cite{Chapelle2010W1Hardness} showed 
there are infinitely many sets $\sigma$ and $\rho$ of integers for which deciding for a given graph $G$
if it has a $(\sigma, \rho)$-dominating set is $W[1]$-hard, when parameterized by treewidth; if both testing for a given integer $p$ if it is a member of $\sigma$, and if it is a member in $\rho$ is log-space decidable, then
one easily verifies that 
\textsc{$(\sigma,\rho)$-Domination} is
in XNLP with pathwidth as parameter and in
XALP with treewidth as parameter. 
We conjecture that for many pairs of sets $(\sigma,\rho)$, it is also possible to show for \textsc{$(\sigma,\rho)$-Domination}
XALP-hardness with treewidth as parameter and XNLP-hardness with pathwidth as parameter, with reductions
from \textsc{Generalized Unary Bin Packing}. 

Some existing XNLP-hardness and XALP-hardness proofs from the literature
\cite{BodlaenderGJJL22,BodlaenderGJPP22a,BodlaenderS26}
can be restated using
\textsc{Generalized Unary Bin Packing}. This applies, in particular, to \textsc{Capacitated Dominating Set},
\textsc{Capacitated Red-Blue Dominating Set}, \textsc{Capacitated Vertex Cover}, and \textsc{Target Set Selection} with pathwidth and treewidth as parameters.

One reason why XNLP-hardness and XALP-hardness results are interesting stems from a conjecture of Pilipczuk and Wrochna~\cite{PilipczukW18} --- that implies, when true,
that there is no algorithm for an XNLP-hard problem that simultaneously uses
$n^{f(k)}$ time and $g(k)n^{O(1)}$ memory, for functions $f$ and $g$.

We mention two directions for further work. First, an exploration of other
problems that can be shown with help of a reduction from \textsc{Generalized Unary Bin Packing} to be complete for XNLP and/or XALP with pathwidth/treewidth
as parameter probably will give new interesting results.

Second, a harder open problem is the complexity of \textsc{Unary Bin Packing}, with the number of bins as parameter. This problem is known to be W[1]-hard \cite{jansen2013bin}, and can be easily seen to be in XNLP, but we conjecture
that it is neither complete for XNLP nor for any class in the W-hierarchy; it thus is an interesting, but possibly hard challenge to find a class of parameterized problems for which this problem is complete.


\section*{Authorship and AI Assistance}

The authors developed all original mathematical ideas, results, and proofs presented in this paper.
ChatGPT, Claude, and Gemini were used to assist with text editing, figure preparation, and proofreading.

\bibliographystyle{plainurl}
\bibliography{papers}

\end{document}